\documentclass[10pt,a4paper]{article}

\usepackage{graphicx}
\usepackage{amsmath}
\usepackage{amssymb}
\usepackage{geometry}
\usepackage{setspace}
\usepackage{cite}
\usepackage{hyperref}
\usepackage{placeins}
\usepackage{authblk}

\hypersetup{
    pdftitle={A Chip-Scale Quantum-Anchored Laser Powered by a MEMS Microcell},
    pdfauthor={Suyang Wei, Zheng Xiao, Xiaomin Qin, Bowei An, Shuo Jia, Jifeng Qu, Wengao Lu, Wei Wang, Tiantian Shi, Jingbiao Chen},
    colorlinks=true,
    linkcolor=blue,
    citecolor=blue,
    urlcolor=blue
}

\title{\textbf{A Chip-Scale Quantum-Anchored Laser Powered by a MEMS Microcell}}

\makeatletter
\renewcommand{\AB@authnote}[1]{}
\makeatother
\author{Suyang Wei\textsuperscript{1}, Zheng Xiao\textsuperscript{1}, Xiaomin Qin\textsuperscript{1}, Bowei An\textsuperscript{2,*}, Shuo Jia\textsuperscript{3},\\
Jifeng~Qu\textsuperscript{3,*}, Wengao Lu\textsuperscript{2}, Wei Wang\textsuperscript{2,4}, Tiantian Shi\textsuperscript{2,4,*}, Jingbiao Chen\textsuperscript{1,4,5}}
\affil[1]{School of Electronics, Peking University, No. 5 Yiheyuan Road, Haidian District, Beijing 100871, China}
\affil[2]{School of Integrated Circuits, Peking University, No. 5 Yiheyuan Road, Haidian District, Beijing 100871, China}
\affil[3]{Center for Advanced Measurement Science, National Institute of Metrology, Beijing 100029, China}
\affil[4]{National Key Laboratory of Advanced Micro and Nano Manufacture Technology, Peking University, No. 5 Yiheyuan Road, Haidian District, Beijing 100871, China}
\affil[5]{Hefei National Laboratory, Hefei 230088, China}
\affil[*]{Corresponding authors: Bowei~An (\href{mailto:anbowei@pku.edu.cn}{anbowei@pku.edu.cn}), Jifeng~Qu (\href{mailto:qujf@nim.ac.cn}{qujf@nim.ac.cn}), and Tiantian~Shi (\href{mailto:tts@pku.edu.cn}{tts@pku.edu.cn}; School of Integrated Circuits, Peking University, No. 5 Yiheyuan Road, Haidian District, Beijing 100871, China)}
\date{}

\begin{document}

\maketitle

\begin{abstract}
Compact quantum sensors require chip-scale lasers referenced to atomic transition frequencies. However, conventional integrated lasers lack intrinsic resonance seeking, compromising environmental robustness and permitting unconstrained frequency excursions. Here we demonstrate a chip-scale quantum-anchored laser that enables geometry-independent, atom-referenced frequency selection and autonomously aligns with the cesium $\mathrm{D}_2$ line at $852~\mathrm{nm}$. To realize this, a purpose-designed cesium microcell, fabricated using microelectromechanical systems technology, forms an intracavity, sub-1~mL Faraday anomalous dispersion optical filter whose response is quantitatively optimized for spectrally confined, low-drift lasing at either $6\mathrm{S}_{1/2}, F=4 \rightarrow 6\mathrm{P}_{3/2}, F'$ transitions or the $\mathrm{D}_2$ line center. We further validate the laser as a local oscillator for a compact optical frequency standard using modulation transfer spectroscopy, achieving a state-of-the-art frequency stability of $2.30\times10^{-13}/\sqrt{\tau}$. These results establish a practical route toward chip-scale, field-deployable laser sources for quantum sensing applications.

\end{abstract}

\section{Introduction}

Quantum sensing and precision measurement technologies are advancing from laboratory instruments toward fully integrated, compact and field-deployable atomic platforms\cite{Kitching2018ChipScaleAtomicDevices,Degen2017QuantumSensing,Kitching2011AtomicSensorsReview}. Portable atom-interferometric sensors have enabled precision inertial and gravitational measurements outside laboratory environments\cite{Vovrosh2023PortableAtomInterferometry,Bongs2019AtomInterferometricSensors,Stray2022QuantumGravityCartography}. Microfabricated magnetometers have provided compact platforms for biomagnetic detection and high-quality magnetic-field mapping\cite{Shah2007SubpicoteslaMicrofabricatedVapourCell,Boto2018WearableMEG,Schwindt2004ChipScaleMagnetometer,Sheng2017MicrofabricatedGradiometer,Gotardo2023WaveguideOptomechanicalMagnetometer,Hu2024IntegratedOpticalRotation}. Recent progress in mobile optical clocks\cite{Roslund2024,Hilton2025,Grotti2018TransportableOpticalClock}, chip-scale atomic beam clocks\cite{Martinez2023ChipScaleBeamClock}, and decades of effort in chip-scale vapor-cell clocks\cite{Kitching2024NextGenerationCSAC,Knappe2005RbCSAC,Knappe2004MicrofabricatedAtomicClock} have extended precision frequency references toward mobile timing, synchronization and navigation. Such systems require every functional unit to be miniaturized and integrated into a robust package. The laser is the most demanding of these units, because it interacts with the atomic medium directly and determines the fidelity of interrogation response. For compact atomic platforms, it must combine a small footprint and robust operation, with narrow linewidth and tunability to a specific atomic transition; more importantly, it must sustain alignment with that transition under practical conditions. These requirements motivate chip-scale laser sources whose frequency is referenced to the atomic resonance itself.

In most atomic systems, this role is filled by external-cavity diode lasers (ECDLs)\cite{Li2026ECDLAtomGravimetryReview}, distributed Bragg reflector (DBR) lasers\cite{Newman2019PhotonicIntegratedOpticalClock,Huang2019SubKHzIntegratedSiliconLasers,Siddharth2024ExtendedDBRLasers} and self-injection-locked lasers\cite{Jin2021HertzLinewidthSemiconductorLasers,CoratoZanarella2023ChipScaleLasers,Li2023SelfInjectionLockedSHG780nm,Prokoshin2024SelfInjectionLocked780nm}. In these light sources, the frequency selection is determined by geometry-sensitive dispersive or interferometric elements, such as gratings and microresonators. The output is therefore vulnerable to vibration and alignment drift, with no mechanism to constrain it to the atomic resonance. Active locking can deliver high frequency stability through external spectroscopy and electronic servo feedback, but the laser itself is not inherently resonance-seeking: the lock must be reacquired after each power cycle and may be interrupted during continuous field operation. These limitations motivate a laser architecture in which the atomic reference is incorporated directly into the laser cavity, to provide intrinsic resonance alignment.

The Faraday anomalous dispersion optical filter (FADOF) converts the dispersive response of alkali metal atoms near resonance into a narrowband transmission window\cite{Ohman1956SelectiveMagneticRotation}, providing an atom-referenced frequency-selective element. Placed inside an external cavity, the FADOF provides filtered optical feedback whose spectral selectivity is set solely by the quantum response of the alkali vapor. Laser oscillation therefore forms preferentially near the atomic transition and remains confined to the FADOF transmission feature, a condition we term quantum-anchored. The scheme has been demonstrated in desktop laboratory systems\cite{Wanninger1992ResonantFaradayStabilization,Tao2015RbFaradayLaser,Wang2025CompactFaradayOFS,Liu2025TurnKeyVoigtOFS}. However, existing implementations rely on macroscopic glass-blown vapor cells, which demand bulky permanent magnet assemblies and power-intensive heating to achieve desired frequency selectivity. Their size, weight, power consumption, and cost (SWaP-C) remain major obstacles to integration in chip-scale atomic devices and to reliable field deployment.

Microelectromechanical systems (MEMS) technology removes these obstacles by enabling wafer-level batch fabrication of alkali-vapor microcells, in which atomic vapor is confined within miniature, lithographically defined silicon chambers\cite{Liew2004MicrofabricatedAlkaliVaporCells}. The microcell geometry further enables compact high-field magnet configurations and low-power thermal control, removing key barriers to FADOF miniaturization. Fabricating the cell is only part of the problem, however: the microcell, the FADOF and the laser diode must be co-designed for stable quantum-anchored lasing over prolonged operation and varying environmental conditions.

In this work, we demonstrate a chip-scale quantum-anchored $852~\mathrm{nm}$ laser built around a purpose-designed $5\times10\times2~\mathrm{mm}^3$ three-chamber cesium microcell. Within a $25.84~\mathrm{mL}$ prototype, the laser oscillates autonomously near the Cs $6\mathrm{S}_{1/2}, F=4 \rightarrow 6\mathrm{P}_{3/2}, F'=3,4,5$ transitions at $852.35~\mathrm{nm}$ using a $0.64~\mathrm{mL}$ FADOF, with a free-running wavelength drift of $11.85~\mathrm{fm/h}$ ($4.90~\mathrm{MHz/h}$), one order of magnitude lower than a commercial ECDL\cite{NewFocusVantageTLB7115Datasheet}. The laser also achieves \(\mathrm{D}_2\)-line-centered operation at \(852.34~\mathrm{nm}\) with a tailorable tuning bandwidth using a \(0.98~\mathrm{mL}\) FADOF. Quantitative modeling and optimization of the MEMS-FADOF response, together with tailored designs of the gain medium and permanent magnets, underpin these results. We further validate the laser as a local oscillator for turnkey active atomic stabilization by locking it to a cesium hyperfine reference using modulation transfer spectroscopy (MTS), achieving a Lorentzian linewidth of $752~\mathrm{Hz}$ and a fractional frequency stability of $2.30\times10^{-13}/\sqrt{\tau}$. Together, these results establish a practical foundation for integrating quantum-anchored light sources into chip-scale quantum sensors and atomic systems.

\section{Results}

\subsection{Laser Design}

\begin{figure}[htbp]
    \centering
    \includegraphics[width=\linewidth]{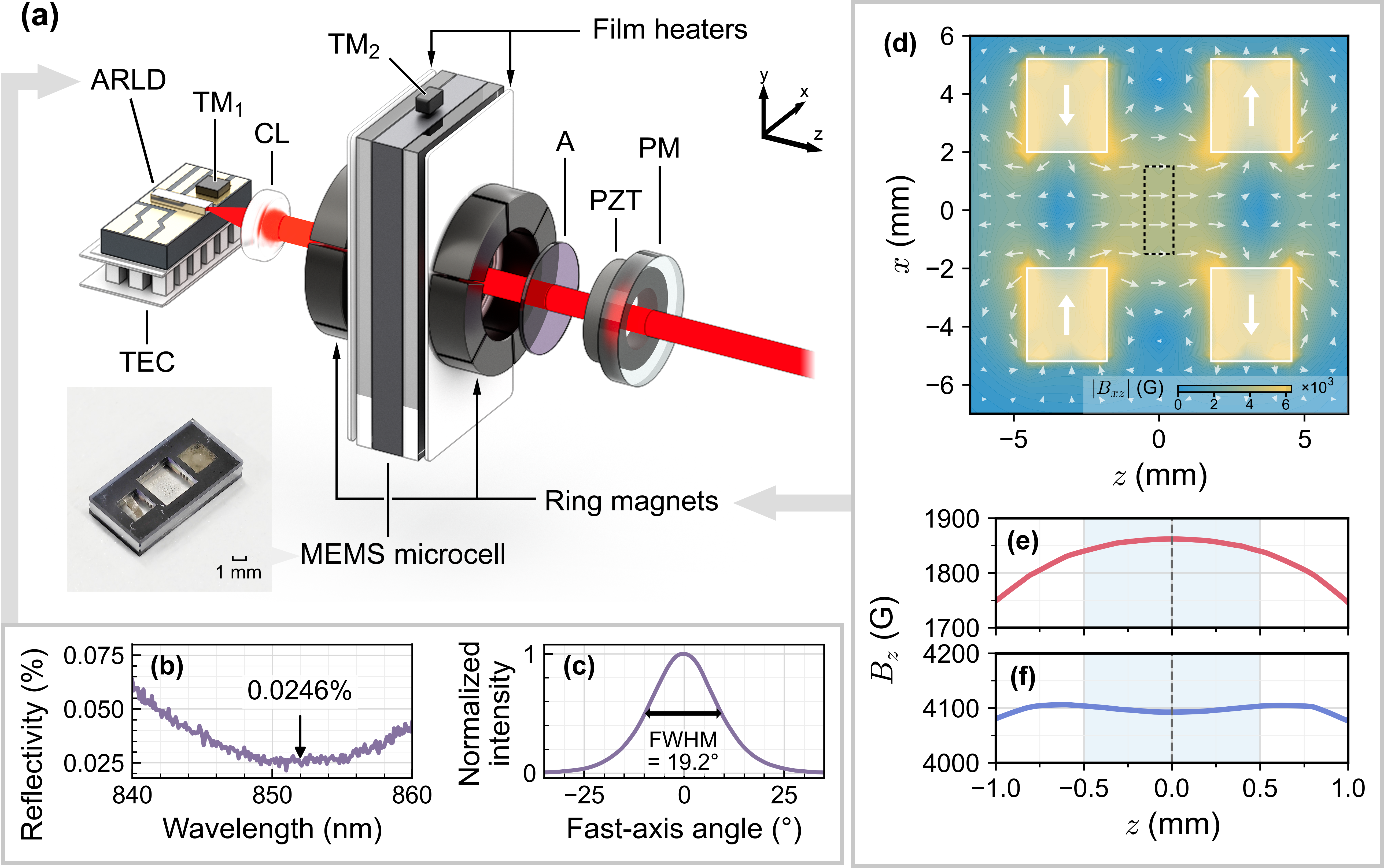}
    \caption{Architecture and component design of the quantum-anchored laser. (a) Schematic of the quantum-anchored laser architecture, and a photograph of the MEMS microcell. $\mathrm{TM}_1$, $\mathrm{TM}_2$, thermistors; ARLD, anti-reflection-coated laser diode; CL, collimating lens; TEC, thermoelectric cooler; A, analyzer; PZT, piezoelectric transducer; PM, partially reflective mirror. (b) Measured residual reflectivity spectrum of the AR coating on the output facet of the ARLD. (c) Calculated fast-axis far-field profile of the ARLD, with a full width at half maximum (FWHM) divergence angle of $19.2^\circ$. (d) Simulated $x$--$z$ plane magnetic field profile, with a nominal central axial field of $4100~\mathrm{G}$. The color map represents the projected field magnitude $|B_{xz}|$, and the small arrows indicate the field direction. White rectangles outline the ring-magnet cross-sections, and the white arrows inside indicate magnetization directions. The black dashed rectangle outlines the central microcell chamber. (e,f) Axial magnetic field $B_z$ over the central $\pm 1~\mathrm{mm}$ region for the nominal $1850~\mathrm{G}$ and $4100~\mathrm{G}$ configurations, respectively. The interaction region ($\pm0.5~\mathrm{mm}$) is highlighted in blue.}
    \label{fig:laser-architecture}
\end{figure}

The quantum-anchored laser uses a semiconductor-gain external-cavity architecture in which a MEMS-FADOF provides atom-referenced frequency selection and a partially reflective mirror returns the spectrally filtered light to the gain medium (Fig.~\ref{fig:laser-architecture}(a)).

A custom-designed anti-reflection-coated laser diode (ARLD) serves as the gain medium. An aspheric collimating lens (CL) is positioned directly in front of the diode facet and precisely aligned using a mechanical arm, producing a beam with Gaussian-fitted $1/e^2$ diameters of $1.11~\mathrm{mm} \times 0.62~\mathrm{mm}$. A thermoelectric cooler (TEC) and thermistor are soldered beneath the diode chip to provide active temperature control.

The laser diode must provide sufficient optical gain near the Cs $\mathrm{D}_2$ wavelength while leaving the dominant frequency selection to the MEMS-FADOF. We therefore incorporate a custom $1.5~\mathrm{mm}$-long quantum-well edge-emitting $852~\mathrm{nm}$ ARLD to suppress competing diode Fabry-Pérot cavity oscillation while maintaining efficient atom-referenced external-cavity lasing. Its output facet employs an ultra-low-reflectivity Ta$_2$O$_5$/Al$_2$O$_3$ multilayer AR coating with a residual reflectivity below 0.03\% near $852~\mathrm{nm}$, as shown in Fig.~\ref{fig:laser-architecture}(b). The diode epitaxy features an asymmetric, large-area waveguide that expands the fast-axis mode, yielding an optical confinement factor\cite{Huang1996OpticalConfinement} of $\Gamma_{\mathrm{OCF}}=0.8\%$ and reducing the full-width-at-half-maximum (FWHM) divergence to $19.2^\circ$. Independent optimization of the waveguide and confinement layers limits the waveguide internal loss to $0.65~\mathrm{cm^{-1}}$ and maintains stable fast-axis fundamental-mode operation. Here, the reduced divergence allows efficient collimation to a smaller beam, minimizing clipping loss in the compact package, and the low internal loss keeps the external-cavity threshold at a practical level. The confinement factor, together with the AR coating, holds the residual diode-cavity threshold above the external-cavity operating current. Experimentally, the diode exhibits no lasing up to $250~\mathrm{mA}$ without external feedback.

The FADOF module consists of the MEMS microcell, two thin-film heaters and a thermistor for cell-temperature control, two ring magnets for generating an axial magnetic field, and a linear polarizer serving as the analyzer, which is oriented orthogonally to the principal polarization axis of the ARLD. During external-cavity lasing, the intrinsic anisotropy of the ARLD yields a predominantly linear polarization, so that no input polarizer is required, reducing complexity and loss.

The ring magnets are designed to exploit the narrow magnetic gap provided by the MEMS cell, so that a millimeter-scale assembly generates the required strong, uniform axial field across the interaction length. Each ring magnet is divided into sector units and magnetized radially, with the magnetization of one ring directed toward the center and that of the other directed outward, as shown in Fig.~\ref{fig:laser-architecture}(d). When placed on opposite sides of the microcell, the rings form a compact flux-concentrating configuration. In this work, two magnet configurations are designed to provide axial magnetic fields of $1850~\mathrm{G}$ and $4100~\mathrm{G}$, respectively; the rationale for these values is discussed in Section~\ref{sec:theoretical-analysis}. The $4100~\mathrm{G}$ magnet has an outer diameter of $9.6~\mathrm{mm}$, an inner diameter of $4.0~\mathrm{mm}$, and a thickness of $2.75~\mathrm{mm}$. The $1850~\mathrm{G}$ magnet has an outer diameter of $8.10~\mathrm{mm}$, an inner diameter of $5.0~\mathrm{mm}$, and a thickness of $1.8~\mathrm{mm}$. Simulated magnetic field distributions are shown in Fig.~\ref{fig:laser-architecture}(d--f); over the central $\pm 1~\mathrm{mm}$ region, the peak-to-peak $B_z$ variation is $116.1~\mathrm{G}$ for the $1850~\mathrm{G}$ setup and $29.7~\mathrm{G}$ for the $4100~\mathrm{G}$ setup.

External-cavity optical feedback is provided by an 80\% partially reflective mirror (PM), balancing output power and feedback strength. The mirror is bonded to a piezoelectric transducer (PZT), which provides frequency tuning and a control port for active stabilization. The complete cavity assembly is mounted on a monolithic Invar structure for reduced thermal expansion and vibration sensitivity. The external-cavity length, defined as the distance between the reflective surface of the feedback mirror and the rear facet of the ARLD, is $L_{\mathrm{EC}} = 25~\mathrm{mm}$. The FADOF module is suspended using a Teflon support, providing thermal isolation while maintaining sufficient rigidity.

\begin{figure}[htbp]
    \centering
    \includegraphics[width=0.8\linewidth]{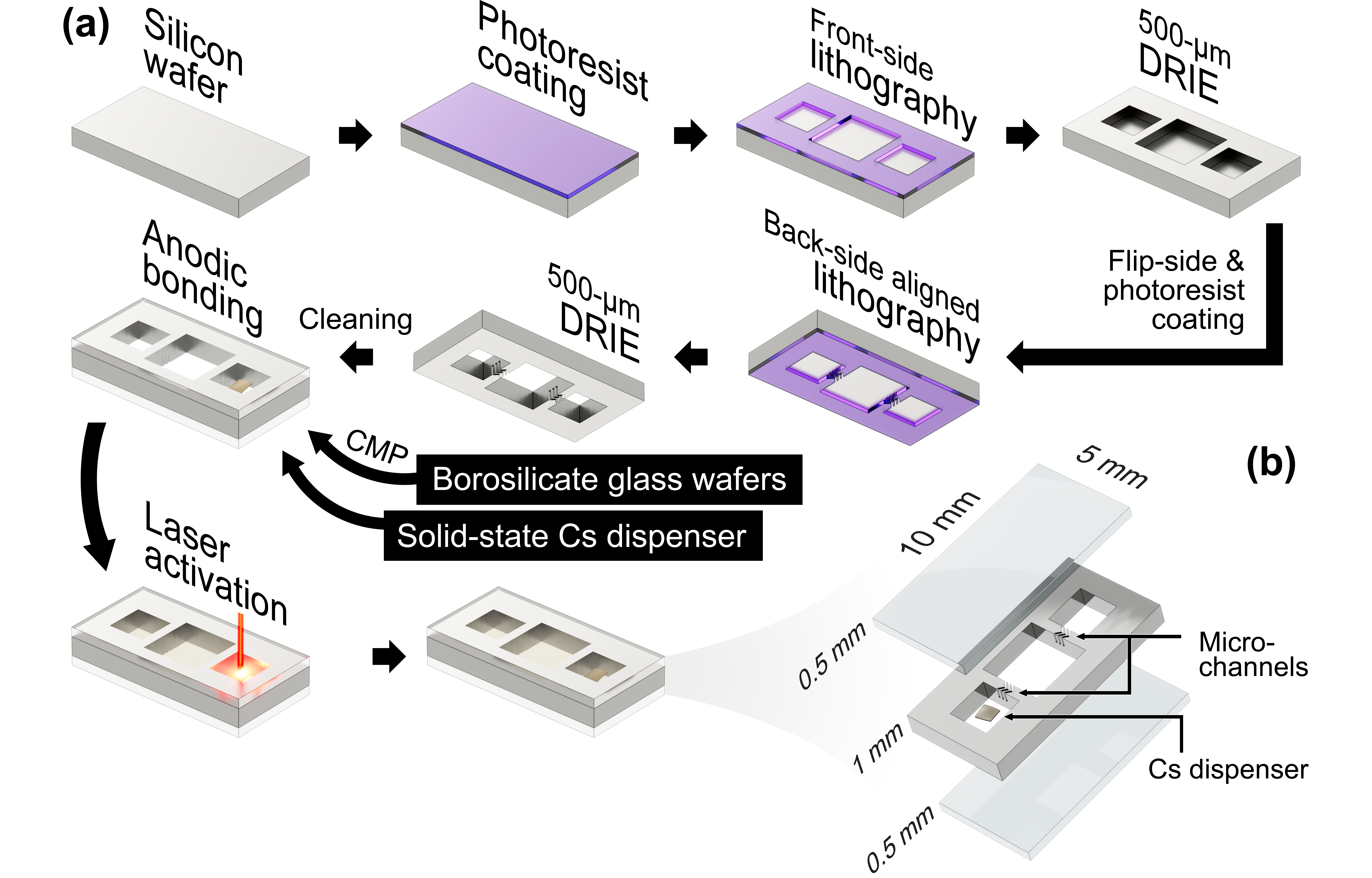}
    \caption{Fabrication and structure of the three-chamber MEMS cesium microcell. (a) Fabrication flow of the three-chamber MEMS cesium microcell. DRIE, deep reactive ion etching; CMP, chemical-mechanical polishing. (b) Exploded schematic showing the layer structure and dimensions of the MEMS microcell.}
    \label{fig:microcell-fabrication}
\end{figure}

The microcell forms part of the optical feedback path, requiring the atom-light interaction region to maintain high optical clarity and low round-trip loss. We therefore design and fabricate a custom three-chamber Cs MEMS microcell specifically for external-cavity frequency selection, shown in Figs.~\ref{fig:microcell-fabrication}(a,b). The $5\times10\times2~\mathrm{mm}^3$ microcell comprises a $1~\mathrm{mm}$-thick silicon layer with three through-etched chambers, anodically bonded between two $0.5~\mathrm{mm}$-thick borosilicate glass plates. The $1~\mathrm{mm}$ silicon thickness is chosen to balance interaction length, small magnetic gap, and through-wafer deep reactive ion etching (DRIE) yield. The $3\times3~\mathrm{mm}^2$ central chamber serves as the main interaction region and contains optically clear cesium vapor. Two adjacent $2\times2~\mathrm{mm}^2$ side chambers serve as vapor-pressure-balancing reservoirs, connected to the central chamber through a set of $0.3~\mathrm{mm}$-wide folded microchannels. To suppress condensation on the optical windows, the film heater traces are concentrated around the central chamber and kept away from the side chambers, maintaining a hotter interaction region and directing condensate into the reservoirs. This prevents Cs condensation in the optical path during the severe thermal transients of repeated start-up and shutdown in field operations.

A post-sealing activation scheme is used to generate Cs vapor from a solid-state dispenser in the dispenser chamber (one of the two side chambers), in which the Cs source remains chemically stable during cell fabrication and is activated after hermetic sealing. This approach avoids direct handling of highly reactive metallic cesium during wafer bonding to minimize contamination. The microchannel geometry is optimized to confine nonvolatile byproducts while permitting gas-phase Cs transport. Detailed fabrication procedures are provided in \hyperref[sec:methods-microcell-fabrication]{Materials and methods}.

Together, these component-level designs deliver efficient atom-referenced lasing, compact magnetic-field generation, and reliable operation in a \(25.84~\mathrm{mL}\) laser package incorporating sub-\(1~\mathrm{mL}\) FADOF modules (\(0.64~\mathrm{mL}\) at \(1850~\mathrm{G}\) and \(0.98~\mathrm{mL}\) at \(4100~\mathrm{G}\)).

\subsection{Theoretical Analysis}
\label{sec:theoretical-analysis}

\begin{figure}[htbp]
    \centering
    \includegraphics[width=\linewidth]{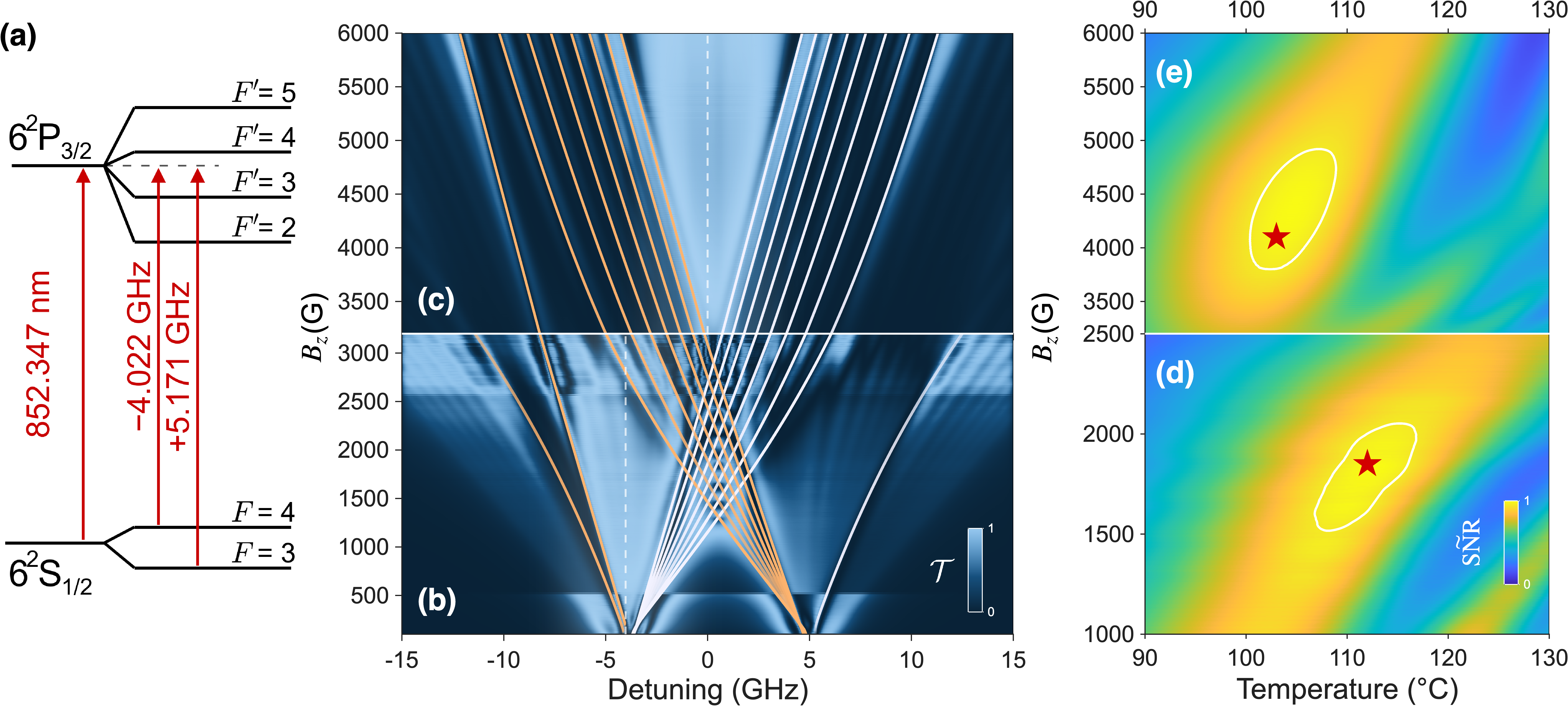}
    \caption{Optimization of the MEMS-FADOF parameters. (a) Hyperfine energy-level structure of the Cs $\mathrm{D}_2$ line. (b,c) Evolution of the FADOF transmission spectrum $\mathcal{T}(\nu)$ with axial magnetic field $B_z$ in the low- and high-field regimes, respectively. For each $B_z$, the spectrum at the temperature that maximizes the SNR is displayed. Orange and white curves indicate the dominant $\sigma^+$ and $\sigma^-$ transition frequencies, respectively; weaker Zeeman-sublevel transition-frequency guides are omitted for clarity. White dashed lines mark the centers $\nu_c$ of the target spectral distributions $\widehat{w}_{\mathrm{tg}}(\nu)$. (d,e) SNR landscapes in the low- and high-field regimes, respectively, each normalized to its maximum within the displayed parameter range, $\widetilde{\mathrm{SNR}}$. White contours enclose the $95~\%$ high-SNR regions. Red stars mark the selected design points at $B_z=1850~\mathrm{G}$ and $T=112^\circ\mathrm{C}$, and at $B_z=4100~\mathrm{G}$ and $T=103^\circ\mathrm{C}$.}
    \label{fig:fadof-score-map}
\end{figure}

The FADOF operates by converting the magnetically modified dispersion of Cs atoms near resonance into a narrow optical transmission feature\cite{Ohman1956SelectiveMagneticRotation}. Near atomic resonances (Fig.~\ref{fig:fadof-score-map}(a)), an axial magnetic field $B_z$ causes Zeeman splitting of the magnetic sublevels (Fig.~\ref{fig:fadof-score-map}(b,c)), producing different complex refractive indices for the $\sigma^+$ and $\sigma^-$ components of a linearly polarized input beam. The differential dispersion produces circular birefringence and frequency-dependent polarization rotation $\theta_r$; the analyzer converts this rotation into transmission $\mathcal{T}\propto\sin^2\theta_r$, providing atom-referenced frequency-selective feedback in an external cavity. Our calculations also include circular dichroism, which arises from the differential absorptive responses and modifies the fine structure of the transmission spectrum. The high-transmission windows analyzed here, however, are governed primarily by circular birefringence.

The transmission spectrum of the MEMS-FADOF is governed by the magnetic-field- and temperature-dependent atomic response of Cs vapor. $B_z$ determines the shifts of the ground- and excited-state Zeeman sublevels; the microcell temperature $T$ controls the Cs vapor pressure and therefore the atomic number density in the interaction region. We develop a quantitative optimization method spanning the full $(B_z,T)$ parameter space, incorporating an atom--light interaction model adapted to the high intracavity optical intensity.

For external-cavity operation, the FADOF should provide sufficient transmission to sustain oscillation while suppressing off-target transmission that could support competing lasing states. Ideally, a broad, uniform high-transmission region should span approximately one external-cavity free spectral range (FSR). We quantify these properties using a shot-noise-limited signal-to-noise ratio (SNR) model, which treats the desired feedback band as a signal spectrum and the total transmitted background as noise.

We introduce a normalized ideal spectral distribution $\widehat{w}_{\mathrm{tg}}(\nu)$, satisfying
\begin{equation}
    \widehat{w}_{\mathrm{tg}}(\nu)\geq 0,
    \qquad
    \int \widehat{w}_{\mathrm{tg}}(\nu)\,d\nu=1.
\end{equation}
This function represents the desired transmission profile and may be constructed for different application scenarios. Here, for external-cavity frequency selection, we use a second-order super-Gaussian
\begin{equation}
    \widehat{w}_{\mathrm{tg}}(\nu)
    =
    \frac{4[\ln(2)]^{1/4}}
    {\Gamma(1/4)\Delta\nu_{\mathrm{FSR}}}
    \exp\!\left[
    -\ln(2)
    \left|
    \frac{2(\nu-\nu_c)}{\Delta\nu_{\mathrm{FSR}}}
    \right|^{4}
    \right],
\end{equation}
centered at $\nu_c$ and with a full width at half maximum of $\Delta\nu_{\mathrm{FSR}}=c/2L_{\mathrm{EC}}\approx6.0~\mathrm{GHz}$.

Denoting the FADOF power transmission by $\mathcal{T}(\nu)$ and the incident light power by $P_{\mathrm{i}}$, the desired transmitted signal power is
\begin{equation}
    P_{\mathrm{s}}
    =
    P_{\mathrm{i}}
    \int
    \widehat{w}_{\mathrm{tg}}(\nu)
    \mathcal{T}(\nu)\,d\nu.
\end{equation}
For a white-noise background with power spectral density $N_0$, the equivalent root-mean-square power fluctuation, arising from photon shot noise of the total transmitted background, is then
\begin{equation}
    \sigma_{P_{\mathrm{b}}}
    =
    \sqrt{
        \frac{h\nu_0}{\eta_{\mathrm{d}}\tau}
        N_0
        \int \mathcal{T}(\nu)\,d\nu
    },
\end{equation}
where $\eta_{\mathrm{d}}$ is the detector quantum efficiency, $\tau$ is the observation time, and $h\nu_0$ is the photon energy near the operating frequency. The resulting SNR is therefore
\begin{equation}
    \mathrm{SNR}
    =
    \frac{P_{\mathrm{s}}}
    {\sigma_{P_{\mathrm{b}}}}
    \propto
    \frac{
        \displaystyle\int
        \widehat{w}_{\mathrm{tg}}(\nu)\mathcal{T}(\nu)\,d\nu
    }{
        \displaystyle
        \sqrt{\int \mathcal{T}(\nu)\,d\nu}
    }.
\end{equation}

A higher SNR indicates a better transmission spectrum, with stronger target-band transmission relative to the total admitted noise. More generally, by choosing an appropriate normalized target function \(\widehat{w}_{\mathrm{tg}}(\nu)\), the same model provides a flexible criterion for evaluating optical filters with different target spectra and application-specific bandwidth requirements.

We apply this method across the full $(B_z,T)$ parameter space. The magnetic-field-dependent evolution of the Zeeman-sublevel structure produces two distinct regimes, characterized by different transmission window positions in the FADOF spectra, with a boundary near $B_z=3200~\mathrm{G}$ (discussed in \hyperref[sec:methods-fadof-response-regimes]{Materials and methods}). We therefore assign a separate optimization target to each regime based on its intended laser function. In the lower-field regime, $B_z<3200~\mathrm{G}$, we target $\nu_c=-4.022~\mathrm{GHz}$, corresponding to the Cs $6\mathrm{S}_{1/2}, F=4 \rightarrow 6\mathrm{P}_{3/2}$ center-of-gravity transition, to favor resonance-aligned feedback; in the high-field regime, $B_z\geq3200~\mathrm{G}$, we target $\nu_c=0$ to favor a transmission window centered on the Cs $\mathrm{D}_2$ line. To highlight the magnetic evolution within each regime, we construct the transmission--$B_z$ heatmaps by selecting, for each $B_z$, the temperature that maximizes SNR, as shown in Figs.~\ref{fig:fadof-score-map}(b,c). In the lower-field regime, transmission windows develop among the strongly overlapping $\sigma^+$ and $\sigma^-$ transition branches, and the optimization identifies a stable window aligned with the $F=4\rightarrow F'$ transitions. The SNR landscape further identifies the robust resonance-aligned high-SNR plateau shown in Fig.~\ref{fig:fadof-score-map}(d), from which we select $1850~\mathrm{G}$ and $112^{\circ}\mathrm{C}$ as the experimental design point. At high field, the system produces a smooth Cs $\mathrm{D}_2$-centered transmission window whose bandwidth increases approximately linearly with magnetic-field strength (Fig.~\ref{fig:fadof-score-map}(c)). Within the high-SNR plateau, we select $4100~\mathrm{G}$ and $103^{\circ}\mathrm{C}$ to access the $\mathrm{D}_2$-centered high-field regime while limiting magnet volume, as marked in Fig.~\ref{fig:fadof-score-map}(e).

\subsection{Laser Characteristics}

\begin{figure}[htbp]
    \centering
    \includegraphics[width=\linewidth]{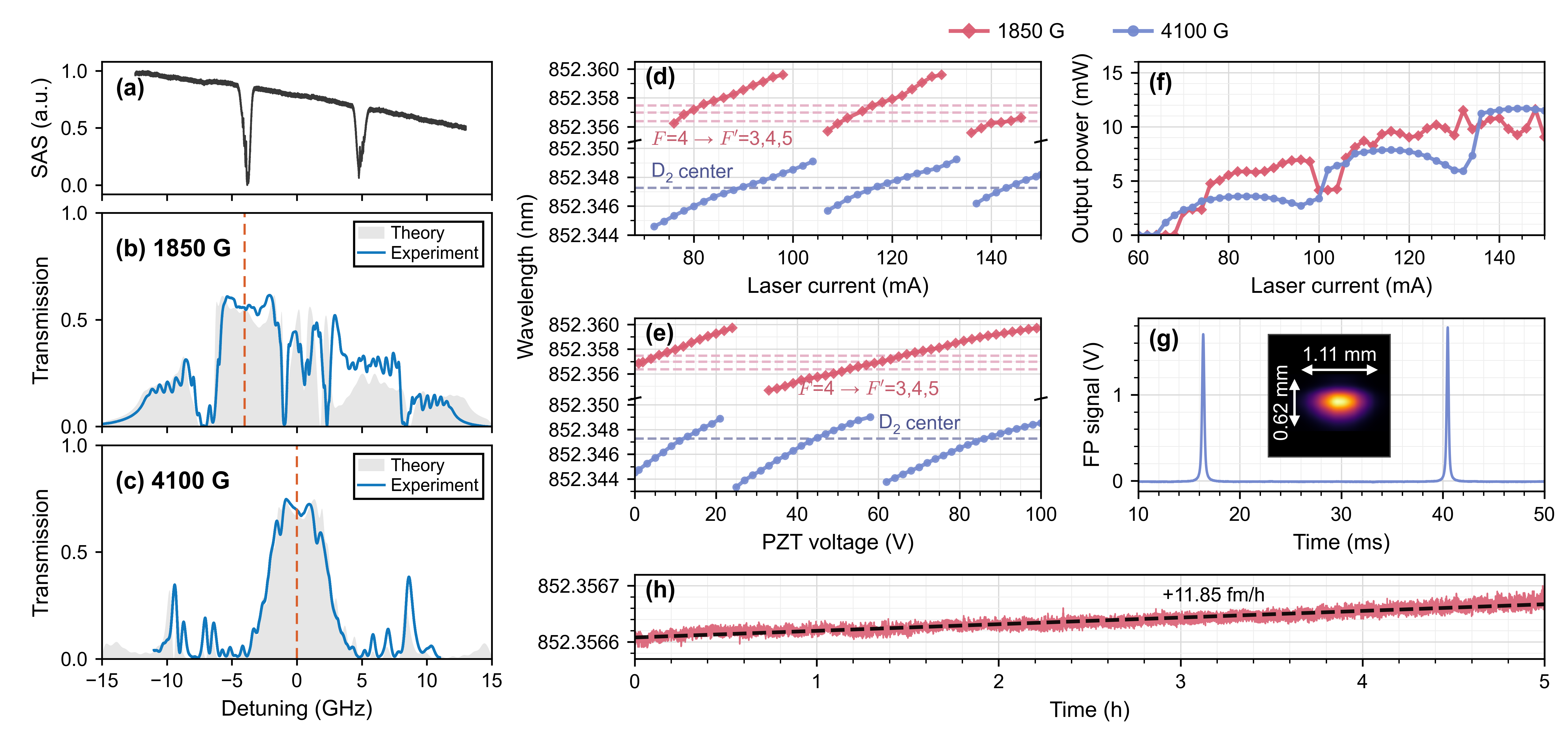}
    \caption{Measured FADOF spectra and output characteristics of the quantum-anchored lasers. (a) Measured Cs $\mathrm{D}_2$-line SAS signal, used as a frequency reference for hyperfine transitions. (b,c) Measured FADOF transmission spectra for the $1850~\mathrm{G}$ and $4100~\mathrm{G}$ configurations, respectively, shown in blue. The gray backgrounds show the corresponding calculated spectra scaled to their experimental maxima. Orange dashed lines indicate the target center frequencies $\nu_c$. In panels (d--f) and (h), red diamonds and blue circles denote the nominal $1850~\mathrm{G}$ and $4100~\mathrm{G}$ magnetic-field configurations, respectively. (d) Output wavelength as a function of laser-diode current. Pink dashed lines indicate the Cs $\mathrm{D}_2$, $F=4\rightarrow F'=3,4,5$ transition wavelengths, and the blue dashed line indicates the Cs $\mathrm{D}_2$-line center. (e) Output wavelength as a function of PZT voltage at a laser-diode current of $120~\mathrm{mA}$. (f) Output power as a function of laser-diode current. (g) Scanning Fabry--Pérot transmission trace of the $4100~\mathrm{G}$ laser, verifying single-longitudinal-mode operation; inset, measured output-beam intensity profile with the Gaussian-fitted $1/e^2$ beam diameters indicated. (h) Long-term free-running wavelength record of the $1850~\mathrm{G}$ laser. The black dashed line is a linear fit, giving a drift rate of $+11.85~\mathrm{fm/h}$.}
    \label{fig:wavelength-characteristics}
\end{figure}

Referenced to the Cs $\mathrm{D}_2$-line saturated absorption spectroscopy (SAS) signal (Fig.~\ref{fig:wavelength-characteristics}(a)), the measured FADOF transmission spectra and corresponding theoretical predictions are shown in Figs.~\ref{fig:wavelength-characteristics}(b,c). For the $1850~\mathrm{G}$ configuration, which corresponds to the resonance-alignment regime, the transmission peaks near the Cs $6\mathrm{S}_{1/2}, F=4 \rightarrow 6\mathrm{P}_{3/2}, F'$ transition window, with a maximum transmittance of 56.4\% and an 80\% bandwidth of $4.46~\mathrm{GHz}$. For the $4100~\mathrm{G}$ configuration, which corresponds to the $\mathrm{D}_2$-centered bandwidth-tailorable regime, the transmission peak is centered near zero detuning, with a maximum transmittance of 74.8\% and an 80\% bandwidth of $3.15~\mathrm{GHz}$.

The wavelength-current characteristics of the $1850~\mathrm{G}$ and $4100~\mathrm{G}$ quantum-anchored lasers are shown in Fig.~\ref{fig:wavelength-characteristics}(d). The two configurations autonomously align to their target atomic resonance regions upon reaching the lasing threshold. As the current increases and the lasing-mode wavelength approaches one edge of the allowed band, the laser switches to the opposite side of the FADOF-defined window through a controlled cavity-mode hop. During stable single-longitudinal-mode operation, the output wavelength remains within $852.355$--$852.361~\mathrm{nm}$ for the $1850~\mathrm{G}$ laser and $852.344$--$852.350~\mathrm{nm}$ for the $4100~\mathrm{G}$ laser, consistent with the respective FADOF passbands. Data affected by local instabilities or multi-longitudinal-mode operation near the mode hops are excluded. Linear fits to the longest continuous segments yield current sensitivities of $0.1435~\mathrm{pm/mA}$ ($-59.2~\mathrm{MHz/mA}$) and $0.1340~\mathrm{pm/mA}$ ($-55.3~\mathrm{MHz/mA}$) for the $1850~\mathrm{G}$ and $4100~\mathrm{G}$ configurations, respectively.

The wavelength-PZT-voltage characteristics, measured at $120~\mathrm{mA}$, are shown in Fig.~\ref{fig:wavelength-characteristics}(e). The FADOF-confined fine-tuning ranges are $5.15~\mathrm{pm}$ and $5.68~\mathrm{pm}$ for the $1850~\mathrm{G}$ and $4100~\mathrm{G}$ configurations, respectively. Using linear fits to the PZT-tuning segments and the PZT displacement sensitivity of $3.3~\mu\mathrm{m}/200~\mathrm{V}$, we obtain cavity-length tuning coefficients of $5.50~\mathrm{pm}/\mu\mathrm{m}$ ($2.27~\mathrm{GHz}/\mu\mathrm{m}$) and $9.86~\mathrm{pm}/\mu\mathrm{m}$ ($4.07~\mathrm{GHz}/\mu\mathrm{m}$) for the two configurations, which are $6.2\times$ and $3.5\times$ smaller than an equivalent nondispersive 25~mm cavity. This most likely arises from FADOF dispersion, which reduces the frequency sensitivity to cavity-length perturbations.

The output power--current characteristics are shown in Fig.~\ref{fig:wavelength-characteristics}(f). External-cavity lasing initiates near $70~\mathrm{mA}$ for the $1850~\mathrm{G}$ configuration and $66~\mathrm{mA}$ for the $4100~\mathrm{G}$ configuration, reaching maximum output powers of $11.61~\mathrm{mW}$ and $11.69~\mathrm{mW}$, respectively, within $150~\mathrm{mA}$. The non-monotonic power variations with current reflect changes in intracavity filter transmission as the lasing mode sweeps across the FADOF passband. Single-longitudinal-mode oscillation is verified by the side-mode-free scanning Fabry--P\'erot trace in Fig.~\ref{fig:wavelength-characteristics}(g), whose inset shows a clean output beam with Gaussian-fitted $1/e^2$ diameters of $1.11~\mathrm{mm}\times0.62~\mathrm{mm}$.

The compact MEMS-centered assembly provides high mechanical rigidity and low thermal expansion. Long-term monitoring with a wavelength meter shows that the $1850~\mathrm{G}$ laser exhibits a peak-to-peak wavelength variation of only $0.11~\mathrm{pm}$ over $5.00~\mathrm{h}$ and a linear-fit drift rate of $11.85~\mathrm{fm/h}$ ($4.90~\mathrm{MHz/h}$), as shown in Fig.~\ref{fig:wavelength-characteristics}(h). Even with this drift, spectral confinement returns the frequency to the resonance range upon reaching the FADOF passband edge.

\subsection{MTS Locking}

\begin{figure}[htbp]
    \centering
    \includegraphics[width=\linewidth]{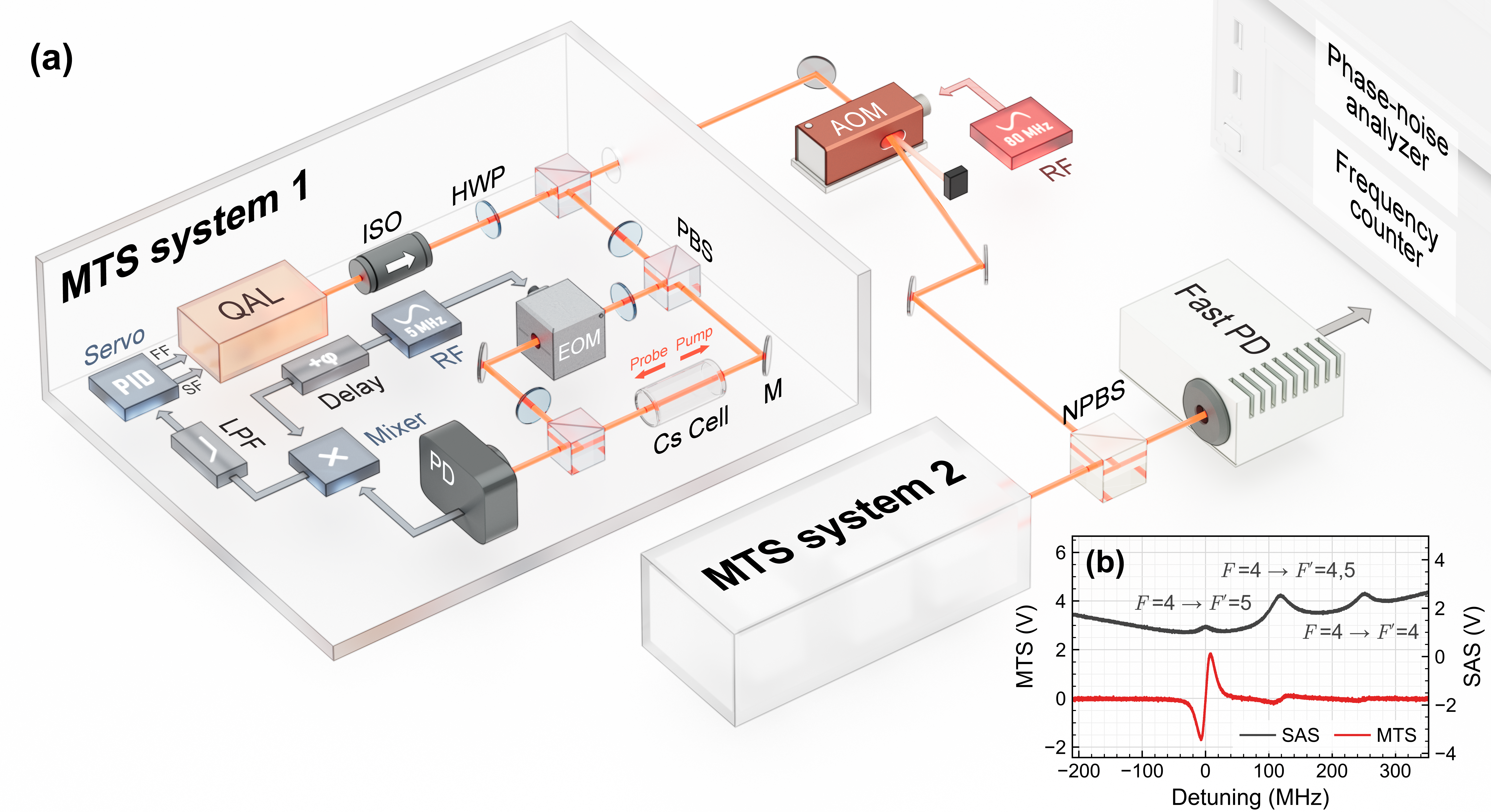}
    \par\vspace{0.25em}
    \includegraphics[width=\linewidth]{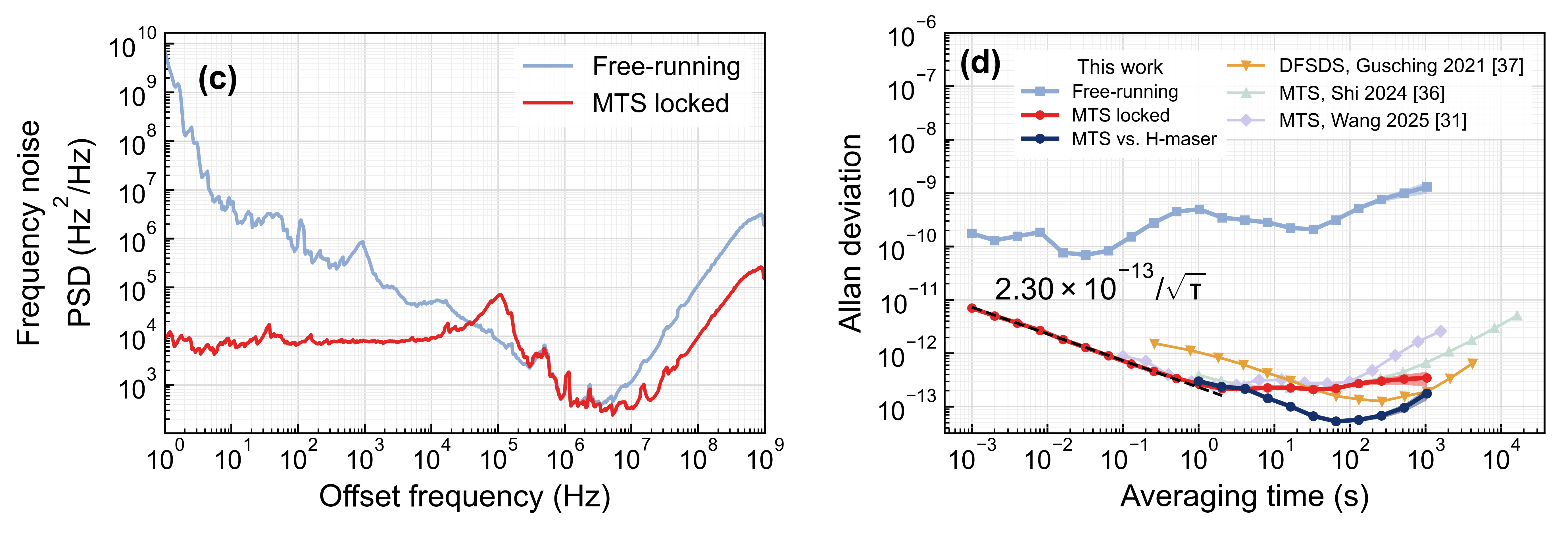}
    \caption{Modulation transfer spectroscopy (MTS) locking, heterodyne characterization, and frequency stability of two MEMS quantum-anchored lasers. (a) Experimental setup. Each quantum-anchored laser is stabilized by a dedicated MTS setup. QAL: quantum-anchored laser based on MEMS microcell; ISO: isolator; HWP: half-wave plate; PBS: polarizing beam splitter; M: mirror; EOM: electro-optic modulator; PD: photodetector; RF: radio-frequency signal source; LPF: low-pass filter; FF and SF: fast and slow feedback; AOM: acousto-optic modulator; NPBS: non-polarizing beam splitter. (b) Measured MTS discriminator signal (red), and saturated absorption spectroscopy (SAS) spectrum (black) for reference. (c) Frequency-noise power spectral density (PSD) in the free-running and MTS-locked states, measured from the beat note between two identical systems. (d) Overlapping fractional-frequency Allan deviations of a single laser, derived from the beat note between two free-running lasers (light blue) and between two MTS-locked lasers (red); the black dashed line shows the inverse-square-root dependence $\sigma_y(\tau)=C/\sqrt{\tau}$ with $C=2.30\times10^{-13}$. The dark blue line shows the beat note between one MTS-locked laser and an optical frequency comb referenced to a hydrogen maser. For comparison, reported MTS results from Shi et al.~\cite{Shi2024DualFrequencyOpticalMicrowave} and Wang et al.~\cite{Wang2025CompactFaradayOFS}, and the dual-frequency sub-Doppler spectroscopy (DFSDS) result from Gusching et al.~\cite{Gusching2021CsMicrocellDFSDS}, are also shown. }
    \label{fig:mts-locking-system}
    \label{fig:frequency-stability-comparison}
\end{figure}

The $1850~\mathrm{G}$ laser is well suited to active spectroscopic stabilization because the FADOF autonomously places its free-running output within the MTS acquisition range around the $\mathrm{D}_2$-line $6\mathrm{S}_{1/2},F=4\rightarrow6\mathrm{P}_{3/2},F'$ resonances. The schematic of the MTS locking system is shown in Fig.~\ref{fig:mts-locking-system}(a). A fraction of the laser output is directed into the MTS setup, where counterpropagating pump and probe beams interact inside a cesium reference cell. The pump beam is phase-modulated by a $5.0~\mathrm{MHz}$ sine wave, and the modulation is transferred to the probe through four-wave mixing in the atomic medium. The transmitted probe beam is detected by a photodetector, and the resulting signal is demodulated and filtered to generate a dispersive frequency discriminator. The servo controller uses this discriminator for fast feedback to the diode current and slow feedback to the PZT voltage.

We construct two nominally identical MEMS quantum-anchored lasers and corresponding MTS locking systems. The output of one laser is frequency-shifted by $80~\mathrm{MHz}$ using an acousto-optic modulator (AOM) before being combined with the other beam for heterodyne characterization. We divide the beat-note frequency-noise spectrum and Lorentzian linewidth by 2 and the Allan deviation by $\sqrt{2}$ to reflect single-laser performance.

The measured MTS discriminator line shape, together with the SAS spectrum for reference, is shown in Fig.~\ref{fig:mts-locking-system}(b). Among the observed transitions, the cycling transition $6\mathrm{S}_{1/2}, F=4 \rightarrow 6\mathrm{P}_{3/2}, F'=5$ provides the highest SNR and is therefore selected as the locking reference. With a pump-beam power of $0.68~\mathrm{mW}$ and a probe-beam power of $0.41~\mathrm{mW}$, the resulting discriminator slope is $354.9~\mathrm{mV/MHz}$.

The frequency-noise spectra of the free-running and MTS-locked lasers, obtained from beat-note measurements, are shown in Fig.~\ref{fig:frequency-stability-comparison}(c). Over the offset-frequency range from $1~\mathrm{Hz}$ to approximately $30~\mathrm{kHz}$, the MTS servo substantially suppresses the frequency noise of the free-running laser, producing a flatter low-offset noise floor. The Lorentzian linewidth inferred as $\Delta\nu_{\mathrm{L}}=\pi S_{\nu,\min}$, where $S_{\nu,\min}$ is the minimum measured frequency-noise power spectral density (PSD), is $1.12~\mathrm{kHz}$ for the free-running laser and is reduced to $752~\mathrm{Hz}$ after MTS locking. The fractional frequency stability is further evaluated from the beat-note signal, as shown in Fig.~\ref{fig:frequency-stability-comparison}(d). After MTS locking, the Allan deviation is reduced by more than two orders of magnitude compared to the free-running state and remains in the $10^{-13}$ range from $0.06~\mathrm{s}$ to $10^3~\mathrm{s}$. A fit to the inverse-square-root dependence $\sigma_y(\tau)=C/\sqrt{\tau}$ over averaging times $\tau$ from $0.001$ to $1~\mathrm{s}$ yields $C=2.30\times10^{-13}$. The corresponding Allan deviations are $2.62\times10^{-13}$ at $\tau=1~\mathrm{s}$ and $3.44\times10^{-13}$ at $\tau=1000~\mathrm{s}$. To reference the locked stability to an independent frequency standard, we also record the beat note between the MTS-locked laser and an optical frequency comb referenced to a hydrogen maser. Its overlapping Allan deviation reaches a minimum of $5.3\times10^{-14}$ at $\tau=65.5~\mathrm{s}$ (Fig.~\ref{fig:frequency-stability-comparison}(d), dark-blue line). For context, Fig.~\ref{fig:frequency-stability-comparison}(d) also includes reported Allan deviations from representative $852~\mathrm{nm}$ optical frequency standards\cite{Shi2024DualFrequencyOpticalMicrowave,Wang2025CompactFaradayOFS,Gusching2021CsMicrocellDFSDS}. The MEMS quantum-anchored laser achieves comparable stability and lower Allan deviation at shorter averaging times compared with state-of-the-art systems. The higher Allan deviation than Ref.~\cite{Gusching2021CsMicrocellDFSDS} at longer averaging times arises from our desktop setup, including the absence of active optical-power stabilization, thermal enclosure and external frequency-counter timebase employed in that work. The beat note against the hydrogen-maser-referenced comb, recorded with an externally referenced frequency counter, reveals a long-term stability potential that the two-laser comparison alone does not capture. We are currently developing an optimized chip-scale version of this compact optical frequency standard (COFS) to mitigate these limitations within a substantially smaller system package.

\section{Discussion}

In this work, we have demonstrated a chip-scale quantum-anchored laser that aligns autonomously and remains spectrally confined near the Cs $6\mathrm{S}_{1/2}, F=4 \rightarrow 6\mathrm{P}_{3/2}, F'$ resonances and the $\mathrm{D}_2$ line center. The laser features a purpose-designed three-chamber Cs microcell integrated into a sub-$1~\mathrm{mL}$ intracavity FADOF whose atomic response is quantitatively optimized. Within a COFS, the laser achieves a Lorentzian linewidth of $752~\mathrm{Hz}$ and a fractional frequency stability of $2.30\times10^{-13}/\sqrt{\tau}$. These results establish a promising light source for compact quantum sensors. More broadly, the atomic-response model and SNR-based optimization provide a transferable framework for designing various application-specific MEMS-FADOFs, including quantum-anchored lasers at other wavelengths, narrow-band background rejection for chip-scale remote sensors, spectroscopic detectors and free-space communication devices.

Future efforts will focus on wafer-level and photonic integration of the quantum-anchored laser. Heterogeneous integration could enable a vertically stacked ECDL in which the III--V gain chip, micro-optics, MEMS microcell, heaters, magnets, MEMS-controlled feedback mirror, and driver circuits are co-packaged on a common platform. A more advanced route is photonic integration, using a vapor-clad waveguide for evanescent atom-light interaction and a Bragg reflector for optical feedback. These approaches could enable fully integrated, wafer-manufacturable quantum-anchored lasers for chip-scale quantum sensors and atomic-physics platforms.

\section{Materials and methods}

\subsection{MEMS Microcell Fabrication}
\label{sec:methods-microcell-fabrication}

Fabrication starts with a $1~\mathrm{mm}$-thick silicon wafer. After wafer preparation, the front side is coated with photoresist, which is patterned to define only the three square chambers; DRIE is then performed to a depth of $500~\mu\mathrm{m}$. The wafer is then flipped, and photoresist is coated and patterned on the back side to define the same chamber openings, but with the microchannel layout. A second backside DRIE step, aligned to the front-side pattern, is then performed to a depth of $500~\mu\mathrm{m}$. As a result, the three chambers are etched through the full silicon thickness, whereas the microchannels remain as $500~\mu\mathrm{m}$-deep trenches. Two Borofloat 33 glass wafers are polished on both sides using chemical-mechanical polishing (CMP) to achieve a surface roughness of $<10~\mathrm{nm}$ and suppress wavefront distortion over repeated cavity round trips. After polishing, the silicon wafer and two glass wafers are aligned and assembled by anodic bonding under a vacuum of $5\times10^{-5}~\mathrm{mbar}$, with the cesium dispenser placed in the dispenser chamber. The bonding process is performed at $350^\circ\mathrm{C}$ under a bonding pressure of $2000~\mathrm{mbar}$ and an applied voltage of $800~\mathrm{V}$.

The dispenser is based on cesium molybdate, $\mathrm{Cs}_2\mathrm{MoO}_4$, mixed with a Zr--Al getter/reducing alloy, and is activated by focused laser heating. The localized high temperature induces a reduction reaction between the cesium salt and the Zr--Al alloy, releasing atomic Cs while leaving the nonvolatile reaction products confined in the dispenser chamber. During activation, the Zr--Al alloy also acts as an in situ getter that sorbs residual reactive gases inside the sealed microcell, helping to preserve the purity of the released Cs vapor.

\subsection{Analysis of FADOF Response Regimes}
\label{sec:methods-fadof-response-regimes}

\begin{figure}[htbp]
    \centering
    \includegraphics[width=0.72\linewidth]{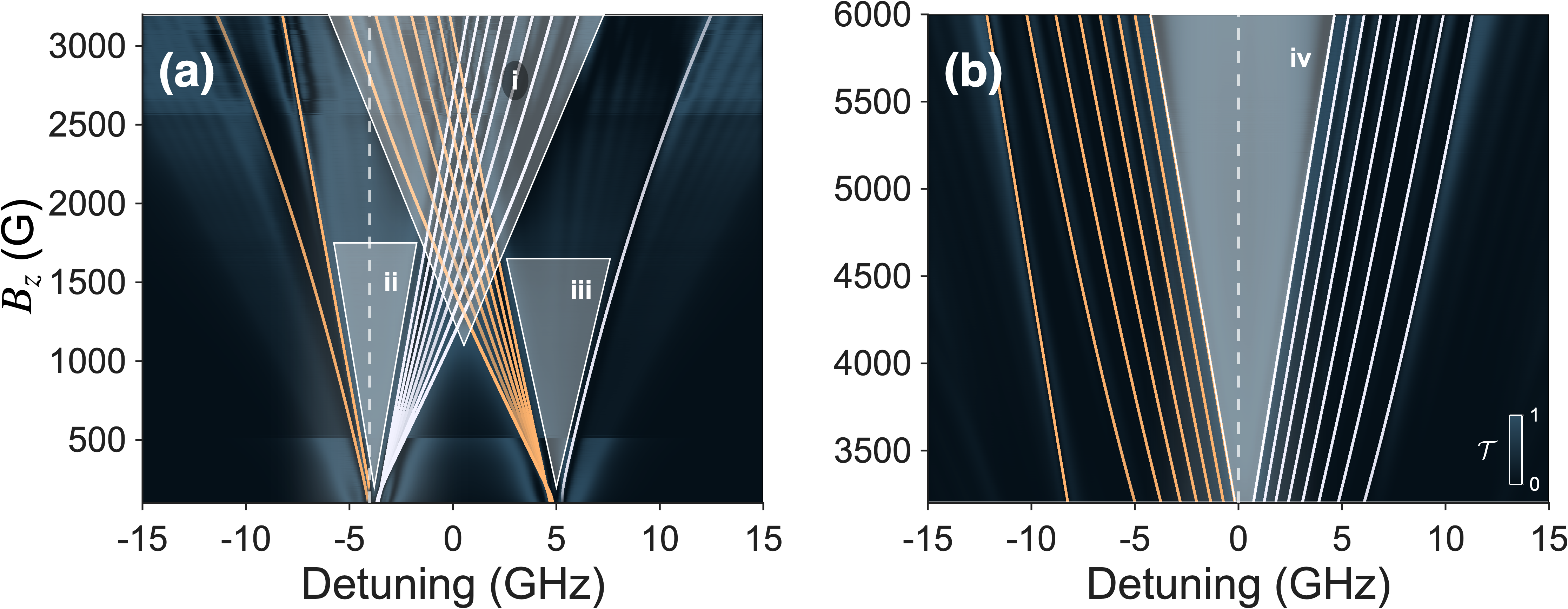}
    \caption{Regional classification of the calculated magnetic-field-dependent FADOF transmission response. (a,b) Calculated transmission maps in the lower-field ($0 \leq B_z \leq 3200~\mathrm{G}$) and high-field ($B_z \geq 3200~\mathrm{G}$) regimes, respectively; the heatmaps and annotations are the same as those in Fig.~\ref{fig:fadof-score-map}(b) and (c). Region (i): strong-intersection region arising from incomplete separation of the $\sigma^+$ and $\sigma^-$ transition groups. Regions (ii) and (iii): Zeeman-sublevel transition-gap regions in which stable, uniform transmission windows emerge, centered on the unperturbed $F=4 \rightarrow F'$ and $F=3 \rightarrow F'$ transition frequencies, respectively. Region (iv): stable $\mathrm{D}_2$-centered transmission region arising at large magnetic fields, where the $\sigma^+$ and $\sigma^-$ transition groups are fully separated.}
    \label{fig:fadof-response-regions}
\end{figure}

We calculate the MEMS FADOF transmission spectra over the full parameter space using the model described in Ref.~\cite{Xiao2026StateDependent}, with an approximate optical intensity of $60~\mathrm{mW/mm^2}$. The calculated spectra exhibit two distinct magnetic-field-dependent evolution regimes, with a transition occurring near $B_z=3200~\mathrm{G}$. The principal spectral regions within these regimes are outlined in Fig.~\ref{fig:fadof-response-regions}.

In the lower-field regime ($0 \leq B_z \leq 3200~\mathrm{G}$), the system remains primarily in the anomalous Zeeman regime, as presented in Fig.~\ref{fig:fadof-response-regions}(a). In this range, the Zeeman shifts are not large enough to clearly separate the $\sigma^+$ and $\sigma^-$ transitions associated with $6\mathrm{S}_{1/2}, F=3 \rightarrow 6\mathrm{P}_{3/2}, F'$ and $F=4 \rightarrow F'$, leading to strong intersection between the two transition groups in region (i). Since the FADOF transmission is governed by the differential dispersion between the two circular components, this overlap produces many field-dependent local cancellation and enhancement points in the polarization rotation angle $\theta_r$. Small variations in $B_z$ can redistribute these features and cause pronounced changes in the transmission spectrum, making its evolution highly non-monotonic and difficult to predict. The same geometry, however, leaves transition-free windows centered near the unperturbed $F=3,4 \rightarrow F'$ frequencies (regions (ii) and (iii)); the neighboring $\sigma^+$ and $\sigma^-$ branches provide differential dispersion, which enables transmission features aligned with atomic resonances. In this work, optimization is performed in region (ii).

The high-field regime, $B_z \geq 3200~\mathrm{G}$, is shown in Fig.~\ref{fig:fadof-response-regions}(b). Here, the system progressively approaches the hyperfine Paschen--Back regime\cite{Staerkind2023CsD2LandeFactor}, and the $\sigma^+$ and $\sigma^-$ transition groups become well separated around the Cs $\mathrm{D}_2$ line center, producing a stable transmission window near zero detuning at suitable cell temperatures, denoted as region (iv). As the level splitting becomes approximately linear with magnetic field, the bandwidth of this centered window also scales approximately linearly with $B_z$, enabling a bandwidth-tailorable optical filter. This provides simple control over the trade-off between tight output-frequency confinement and broader tuning freedom through the magnetic-field configuration.

\section*{Code availability}

The custom MATLAB code used for the quantitative optimization of the MEMS-FADOF parameters is available from the corresponding authors upon reasonable request.

\section*{Data availability}

The datasets that support the plots and findings of this study are available from the corresponding authors upon reasonable request.

\section*{Acknowledgements}

This work was supported by the National Natural Science Foundation of China (62405007); the Quantum Science and Technology-National Science and Technology Major Project (2021ZD0303200); and the Hebei Provincial Natural Science Foundation Basic Research Special Project - 2025 Basic Research Program Proof-of-Concept Project (F2025109009).

\section*{Author contributions}

\begin{flushleft}
S.W.: Conceptualization, Methodology, Investigation, Formal analysis, Writing -- original draft.\\
Z.X.: Methodology, Software, Investigation, Formal analysis, Visualization.\\
X.Q.: Investigation, Resources.\\
B.A.: Conceptualization, Investigation, Supervision, Writing -- review \& editing.\\
S.J.: Investigation, Formal analysis, Data curation.\\
J.Q.: Conceptualization, Supervision, Funding acquisition, Writing -- review \& editing.\\
W.L.: Investigation, Resources.\\
W.W.: Investigation, Resources, Validation.\\
T.S.: Conceptualization, Methodology, Supervision, Writing -- review \& editing.\\
J.C.: Conceptualization, Supervision, Project administration, Funding acquisition, Writing -- review \& editing.
\end{flushleft}
\section*{Conflict of interest}

The authors declare no conflict of interest.

\end{document}